\documentclass[10pt,
 prd,
 twocolumn,
 superscriptaddress,
 numerical,
 showpacs,
 amsmath,amssymb,
 aps,
 nofootinbib,
longbibliography,
 floatfix
]{revtex4-1}

\usepackage{bm}
\usepackage{bbm}
\usepackage{bbold}
\usepackage{cancel}
\usepackage{slashed}
\usepackage{verbatim}
\usepackage{graphicx}
\usepackage{combelow} 
\usepackage{mathtools}
\usepackage[normalem]{ulem}
\usepackage[dvipsnames,svgnames,table]{xcolor}
\usepackage[colorlinks=True,linkcolor=blue,citecolor=blue,urlcolor=blue]{hyperref}

\definecolor{purple}{rgb}{0.8,0,0.6}

\definecolor{battleshipgrey}{rgb}{0.2, 0.52, 0.51}
\definecolor{darkgreen}{rgb}{0.12, 0.5, 0.17}

\newcommand{\Tr}{\mathrm{Tr}}

\allowdisplaybreaks
\begin{document}

\title{Exploring the anomalous Tolman-Ehrenfest law in 1+1 dimensional spin system}

\author{Paolo Braccia}
\affiliation{Theoretical Division, Los Alamos National Laboratory, Los Alamos, New Mexico 87545, USA}

\author{Maxim Chernodub}
\affiliation{Institut Denis Poisson, CNRS UMR 7013, Universit\'e de Tours, Universit\'e d'Orl\'eans, 
Parc de Grandmont, Tours, 37200, France}

\author{Andrea Palermo}
\affiliation{Institut Denis Poisson, CNRS UMR 7013, Universit\'e de Tours, Universit\'e d'Orl\'eans, 
Parc de Grandmont, Tours, 37200, France}

\begin{abstract}
According to the Tolman-Ehrenfest law, a system in a stationary gravitational background exhibits a spatially varying temperature profile even in global thermal equilibrium. This spatial inhomogeneity reflects the fact that thermal energy, like any other form of energy, is subject to gravity. Quantum anomalies can affect thermal fluctuations, leading to a deviation of thermodynamic quantities from their Tolman-Ehrenfest values. By exactly diagonalizing a lattice spin system, we investigate the properties of free Dirac fermions in curved (1+1)-dimensional spacetime, focusing on the anomalous contribution to the local energy density. Our numerical results support the predictions of continuum quantum field theory, demonstrating, in particular, that sufficiently strong spatial variations of the gravitational background can render the local energy density negative. 
\end{abstract}

\date{\today}

\maketitle

\section{Introduction}


In condensed-matter physics, heat transport in solids is commonly described as a linear-response reaction of the system to an applied temperature gradient $\boldsymbol{\nabla} T({\boldsymbol r})$. The seminal idea of Luttinger~\cite{Luttinger1964} is to mimic this non-mechanical thermal force by a weak, time-independent and spatially inhomogeneous gravitational potential $\phi({\boldsymbol r})$ that couples to the energy density of the system. The Luttinger equivalence,
\begin{align}
    {\boldsymbol{g}} = - \boldsymbol{\nabla}\phi({\boldsymbol r}) \equiv \,\frac{\boldsymbol{\nabla}T({\boldsymbol r})}{T({\boldsymbol r})}
\label{eq_Luttinger}
\end{align}
allows to compute thermal transport coefficients using standard Kubo formulas in a system subjected to the gravitational acceleration ${\boldsymbol{g}}$, given by a gradient of the gravitational potential $\phi$, and then reinterpret the results for a system subjected to a temperature gradient $\boldsymbol{\nabla}T$ in the absence of an external gravitational force~\cite{Cooper:1997pbv, Tatara2015}. 

The Luttinger formula~\eqref{eq_Luttinger} has roots in classical thermodynamics in a gravitational field, which has been elaborated earlier by Tolman and Ehrenfest~\cite{Tolman1930, Tolman1934}. The Tolman-Ehrenfest (TE) law states that thermal equilibrium in a static gravitational field is achieved at an inhomogeneous local red-shifted temperature $T({\boldsymbol r})$:
\begin{align}
    T({\boldsymbol r})\sqrt{g_{00}({\boldsymbol r})} = T_0 = \mathrm{const}\,,
    \label{eq_TE}
\end{align}
where $T_0 = T({\boldsymbol r}_0)$ is a fixed reference temperature at the point ${\boldsymbol r} = {\boldsymbol r}_0$, where $g_{00}({\boldsymbol r}_0) = 1$. In the Newtonian weak-field limit, $g_{00}({\boldsymbol r}) \simeq 1 + 2\phi({\boldsymbol r})/c^{2}$, a gradient applied to both sides of the TE formula~\eqref{eq_TE} leads to the Luttinger relation~\eqref{eq_Luttinger}~\cite{LandauLifshitzV5}. The TE correspondence extends to stationary media subjected to a rigid rotation and uniform acceleration that are consistent with the notion of a global thermal equilibrium in relativistic statistical mechanics~\cite{BecattiniGrossi2015, Becattini2018, Becattini:2020qol,Palermo:2021hlf}. 

The thermodynamic relations~\eqref{eq_Luttinger} and \eqref{eq_TE} follow from classical thermodynamic arguments based on the conservation of energy and momentum in curved spacetime. Quantum fluctuations can substantially affect classical thermodynamics via quantum anomalies and, consequently, modify how the weight of heat responds to gravity~\cite{Bermond2024}. The associated anomalous quantum effects, which we call collectively ``gravitational anomalies'', are especially pronounced in 1+1 dimensions. 

The aim of our article is to check numerically the analytical features of quantum gravitational anomalies, discussed already in Ref.~\cite{Bermond2024}, in a more realistic setup of a one-dimensional spin system taking into account discretization effects. To make our discussions transparent, we consider neutral massless fermion fields that are insensitive to the electromagnetic background while being, at the same time, exposed to spacetime curvature or, equivalently, to temperature gradients. 

Exploiting the free-fermionic nature of the system, we exactly diagonalize its Hamiltonian using the standard representation of $SO(2n)$, where $n$ is the number of fermionic modes. After accounting for lattice discretization effects and the vacuum contribution, we investigate the energy density in various inhomogeneous gravitational backgrounds and confront them with predictions coming from the continuum field-theoretical model~\cite{Bermond2024}.

The structure of the paper is as follows. In Section~\ref{sec_symmetries}, we discuss classical symmetries and quantum anomalies of a scale-invariant system in one spatial dimension, as well as the anomalous thermodynamics formulated in (1+1)D continuum spacetime. In Section~\ref{sec_fermionic_thermal_covariances}, we describe an exact diagonalization method in a lattice system that allows us to compute the eigenspectrum of a massless fermionic Hamiltonian and the associated energy density. In Section~\ref{sec_anomaly_computed}, we numerically study the thermal response of the lattice fermions. We compare the numerical result with the classical Tolman-Ehrenfest prediction and contrast it with the contribution coming from the scale anomaly in the continuum limit. The last section is devoted to our conclusions.

\section{Symmetries and anomalies}
\label{sec_symmetries}

\subsection{Classical symmetries}

Let us consider a generic many-body system of massless particles in a gravitational background. The system possesses several symmetries that lead to classical conservation laws. 

The invariance under spacetime translations implies the conservation of energy and momentum:
\begin{subequations}
\begin{align}
    {(\nabla_\nu {\mathcal T}^{\nu}_{\ \mu})}_{\rm cl} = 0\,, 
\label{eq_Tmunu_conserved}
\end{align}
where $\nabla_\mu$ is a covariant derivative. The components of the energy-momentum (stress-energy) tensor ${\mathcal T}_{\mu\nu}$ encode the local energy density $\varepsilon = {\mathcal T}^{0}_{\ 0}$, the spatial components of pressure $p_i= -{\mathcal T}^{i}_{\ i}$ (with no sum over $i=1,2,3$), the energy current density $J_{\varepsilon}^i \propto {\mathcal T}^{i}_{\ 0}$ and the momentum density $\Pi_i \propto \mathcal{T}^{0}_{\ i}$ in the system.

The scale invariance associated with the absence of a mass (or length) scale at the level of the classical equation of motion leads to a vanishing trace of the energy-momentum tensor: 
\begin{align}
    {({\mathcal T}^{\mu}_{\phantom \mu \mu})}_{\rm cl} = 0. 
\label{eq_Tmunu_traceless}
\end{align}  

Finally, for a Lorentz-invariant theory, the (Belinfante or, equivalently, metric) energy-momentum tensor is symmetric under the interchange of its Lorentz indices:
\begin{align}
    {({\mathcal T}^{\mu\nu})}_{\rm cl} = {({\mathcal T}^{\nu\mu})}_{\rm cl}\,,
\label{eq_Tmunu_symmetric}
\end{align} 
\label{eq_Tmunu_symmetries}
\end{subequations}

In our article, we work with the anomalies related to a curved spacetime background in 1+1 dimensions. We consider a simple diagonal static metric, which corresponds to a general relativistic generalization of an inertial coordinate frame~\cite{Manasse1963}:
\begin{align}
    ds^2 \equiv g_{\mu\nu} d x^\mu d x^\nu = f(x) v_F^2 d t^2 - dx^2, 
	\label{eq_metric1+1}
\end{align}
where 
\begin{align}
    f(x) \equiv g_{00}(x) = e^{2 \phi(x)}\,,
\label{eq_LuttingerMetric}
\end{align}
is a real-valued function of the one-dimensional spatial coordinate~$x$. 

For simplicity, we consider a single massless particle that propagates with the Fermi velocity $v_F$. In one spatial dimension, the modes of this field can be decomposed into the right-movers ($R$) and the left-movers ($L$). The degrees of freedom of $R$- and $L$-movers are encoded in the corresponding central charges, $c_R$ and $c_L$, which may, in general case, be unequal. These central charges play the role of the number of the effective degrees of freedom consistent with conformal-field-theory calculations at a critical point~\cite{Blote1986, Affleck1986}.

\subsection{Quantum anomalies in gravitational background}

Gravitational anomalies violate at least one of the classical relations~\eqref{eq_Tmunu_symmetries}. We treat gravity classically so that the quantum fields of matter are subjected to quantum fluctuations in a classical gravitational background.

The anomalies associated with the presence of a nontrivial gravitational field exhibit themselves in two ways, resulting in a gravitational anomaly and a trace (scale or conformal) anomaly. 

The gravitational anomaly breaks the classical conservation of energy and momentum~\eqref{eq_Tmunu_conserved}~\cite{AlvarezGaum1984, Bardeen1984, Bertlmann2001}:
\begin{align}
	\nabla_\mu {\cal T}^{\mu\nu} =  (c_R - c_L) \frac{\hbar v_F}{96 \pi} \frac{1}{\sqrt{|g|}}
                                    \varepsilon^{\nu\alpha} \nabla_{\alpha} R\,.
\label{eq_gravitational_anomaly}
\end{align}
The scale anomaly implies that the vanishing of the trace of the energy-momentum tensor~\eqref{eq_Tmunu_traceless}, ensured in the classical theory, is no longer valid in the presence of quantum fluctuations~\cite{Capper1974, Christensen1977, Polyakov1981, Duff1994, Bertlmann2001}:
\begin{align}
    {\mathcal T}^\mu_{\phantom\dagger\mu} = (c_R + c_L) \frac{\hbar v_F }{48\pi} R\,.
\label{eq_trace_anomaly}
\end{align}
We adopted a symmetric form of the energy-momentum tensor, ${\mathcal T}^{\mu\nu} = {\mathcal T}^{\nu\mu}$, that respects the classical Lorentz invariance~\eqref{eq_Tmunu_symmetric}. 

In two spacetime dimensions, both anomalies \eqref{eq_gravitational_anomaly} and \eqref{eq_trace_anomaly} are determined by the Ricci scalar $R$ of the curved spacetime, which, for the diagonal metric \eqref{eq_metric1+1} and \eqref{eq_LuttingerMetric}, simplifies to 
\begin{align}
        R = \frac{\partial_x^2 f}{f} - \frac{1}{2} \left(\frac{\partial_x f}{f}\right)^2
        = 2 \bigl[\partial_x^2 \phi + (\partial_x \phi)^2 \bigr] \,.
\label{eq_R_scalar}
\end{align}

The scale anomaly~\eqref{eq_trace_anomaly} affects the weight of heat, which is reflected in the modified Luttinger and Tolman-Ehrenfest relations~\cite{Bermond2024}. Both left- and right-movers feel the gravity in the same way, implying that these modes enter the anomaly~\eqref{eq_trace_anomaly} via their central charges $c_L$ and $c_R$ on an equal basis.

On the other hand, the gravitational anomaly~\eqref{eq_gravitational_anomaly}, is only present when the degrees of freedom associated with right- and left-movers are not equal to each other, $c_R \neq c_L$. This imbalance creates the energy and momentum flows, implying that the gravitational anomaly contributes only to transport phenomena~\cite{Park:2021oqz}.  

In our paper, we work with a single Dirac fermion species that has an equal number of right- and left-moving modes, $c_R = c_L = 1$. Therefore, the gravitational anomaly~\eqref{eq_gravitational_anomaly} vanishes, and the classical conservation law of energy and momentum is not violated~\eqref{eq_Tmunu_conserved}. As a result, all anomalous effects discussed below are associated only with the scale anomaly~\eqref{eq_trace_anomaly}.

\vskip 1mm
\subsection{Anomalous Luttinger and TE relations}

The standard mapping between the temperature gradient and the gradient of the gravitational field in Eq.~\eqref{eq_Luttinger} is local and linear. In regimes with strong spatial variations of temperature $T({\boldsymbol r})$, or, equivalently, when the local curvature of spacetime becomes large, corrections to thermodynamic quantities coming from gravitational anomalies cannot be ignored. Quantum fluctuations modify the Luttinger and Tolman-Ehrenfest relations, Eqs.~\eqref{eq_Luttinger} and ~\eqref{eq_TE} respectively, with nonlinearities and higher derivatives that also lead to two additional energy/length scales~\cite{Bermond2024}.

In the metric of Eqs.~\eqref{eq_metric1+1} and \eqref{eq_LuttingerMetric}, the classical TE relation~\eqref{eq_TE} can be written as follows: 
\begin{align}
    \frac{T^2_{\textrm{\tiny TE}}(x)}{T_0^2} = e^{-2\phi(x)} \,, \qquad\ {\rm [classical]}\,.
    \label{eq_TE_classical}
\end{align}
Applying a gradient to both sides of this equation recovers the classical Luttinger equivalence.

The classical relation Eq.~\eqref{eq_TE_classical} gets quantum corrections arising from the conformal anomaly~\cite{Bermond2024}:
\begin{align}
    \frac{T^2(x)}{T_0^2} =  e^{-2\phi(x)} + \lambda_{T_0}^2\partial_x^2 \phi 
     \,, \qquad\ {\rm [quantum]}\,.
\label{eq_TE_quantum}
\end{align}

The classical Luttinger equivalence, Eq.~\eqref{eq_Luttinger}, gets modified as well:
\begin{align}
     \frac{\partial_x T}{T}  
    =  -\partial_x \phi  +
    \lambda_T^2 (x)\left[(\partial_x\phi) \, \partial_x^2\phi+\frac12\partial_x^3\phi\right] \,.
\label{eq_Luttinger_quantum}
\end{align}
Here,
\begin{align}
	\lambda_{T} = \frac{\hbar v_F }{2\pi k_B T}\,,
    \label{eq_Lambda_T}
\end{align}
is the thermal length. Note that, the thermal length $\lambda_{T_0}$ in the quantum-corrected TE relation~\eqref{eq_TE_quantum} is a coordinate-independent quantity, while in the quantum-corrected Luttinger relation it depends on the local temperature~\eqref{eq_Luttinger_quantum}. 

The transport laws are affected by the linear corrections to the Luttinger relation~\eqref{eq_Luttinger_quantum} since thermal transport is computed within linear-response theory by means of the Kubo formulas. Therefore, the practical interest for the effect of the gravitational anomalies on the thermal transport is played by the linearized relation, $T^{-1} \partial_x T = -\partial_x \phi + \frac{1}{2} \lambda_T^2 (x) \partial_x^3\phi + O(\phi^2)$, which may hold a substantial deviation from the classical relation~\eqref{eq_Luttinger} in the highly varying gravitational/thermal backgrounds. 

In short, in the presence of quantum fluctuations, the classical TE law is no longer valid. Instead, the thermal equilibrium is determined by the scale anomaly, Eq.~\eqref{eq_trace_anomaly}, which provides a quantum version of the TE law. These classical and quantum TE relations, Eqs.~\eqref{eq_TE_classical} and ~\eqref{eq_TE_quantum}, are written for the (1+1)-dimensional metric of Eqs. ~\eqref{eq_metric1+1} and~\eqref{eq_LuttingerMetric}.

\subsection{Anomalous thermodynamics in (1+1)D spacetime in continuum}
\label{sec_thermodynamics} 

The aim of our paper is to determine, using numerical simulations, how quantum corrections affect global thermal equilibrium in a one-dimensional spin model. We aim to recover numerically the quantum-corrected Tolman-Ehrenfest law in the lattice system and compare the results with the analytical calculations in the continuum model. To this end, we consider one species of a neutral, noninteracting, massless Dirac fermion propagating with the Fermi velocity $v_F$ in a curved (1+1)-dimensional spacetime with the coordinates $x^\mu = (x^0, x^1) \equiv (v_F t, x)$. The fermionic field is propagating in a background gravitational field described by the diagonal metric~\eqref{eq_metric1+1}. 

The Dirac Lagrangian in curved spacetime is given by 
\begin{align}
    {\mathcal L}_g = \frac{i\hbar v_F}{2} e^{\mu}_{ a}(x) \Bigl( {\bar \psi} \gamma^a \overset{\leftrightarrow}{\partial_\mu} \psi \Bigr)\,,
\label{eq_L}
\end{align}
where $\psi$ is a Dirac spinor, $\bar\psi = \psi^\dagger \gamma^0$, $e^\mu_{a}$ denotes the zweibein defined by $e^\mu_{a}g_{\mu\nu}e^\nu_{ b}=\eta_{ab}$,  $e^\mu_{a}e^{ b }_\mu=\delta^b_a$, and $e^\mu_{a}e^{a }_\nu=\delta^\mu_\nu$. In this symmetrized version of the Lagrangian, the spinor connection $\omega^{a}_{\phantom a b \mu}$ does not appear.

Equivalently, one can consider the Hamiltonian density operator, which looks especially simple in the curved $1+1$ spacetime with the diagonal metric~\eqref{eq_metric1+1} and \eqref{eq_LuttingerMetric}:
\begin{align}
\label{eq_Hamiltonian_real}
    \hat{h}=-i\hbar v_{F}\gamma^0\gamma^x\frac{\overrightarrow{\partial_x}-\overleftarrow{\partial_x}}{2}.
\end{align}
The Dirac Hamiltonian on a spatial segment $0\leqslant x \leqslant L$,
\begin{align}
\label{eq_hphiBIS}
    H =\int_0^L {\rm d} x\, e^{\phi(x)}\, h(x) ,
\end{align}
is expressed via the Hamiltonian density:
\begin{align}
    h(x) \equiv \psi^\dagger(x) {\hat h} \psi(x)= -i  \hbar v_{F} \psi^\dagger(x)\gamma^0\gamma^x
    \frac{\overrightarrow{\partial_x}-\overleftarrow{\partial_x}}{2} \psi(x)\,. 
\end{align}

The thermodynamic expectation of an operator $\mathcal{O}$,
\begin{align}
	\left\langle \mathcal{O} \right\rangle = \frac{\mathrm{Tr}\, \mathcal{O}\, e^{-\mathcal{G} }}%
         {\mathrm{Tr}\, e^{-\mathcal{G} }}\,,
\end{align}    
is defined with the help of the Gibbs measure:
\begin{align}
    \mathcal{G}  = \frac{1}{k_B T_0} \int_0^L dx \, e^{\phi(x)} \, h(x)\,.
    \label{eq_Gibbs_measure}
\end{align}
The reference temperature $T_0 = T_{\textrm{\tiny TE}}(x_0)$ is the classical Tolman-Ehrenfest temperature at a spatial point $x = x_0$ where $\phi(x_0) = 0$ (the quantum-corrected temperature of Eq.~\eqref{eq_TE_quantum} coincides with $T_0$ at $x_0$ only if, in addition, $\partial_x^2\phi(x_0)=0$), in agreement with the TE relation~\eqref{eq_TE} for the metric~\eqref{eq_LuttingerMetric} and \eqref{eq_metric1+1}. We consider the system at vanishing chemical potentials.

In 1+1 dimensions, the diagonal components of the energy-momentum tensor are the energy density~$\varepsilon = {\mathcal T}^0_{\ 0}$ and the pressure~$p = -{\mathcal T}^x_{\ x}$. In the absence of quantum effects, the classical scale invariance~\eqref{eq_Tmunu_traceless} implies that the energy density and pressure are equal, $p_{\rm cl} = \varepsilon_{\rm cl}$. These thermodynamic quantities are given by the Stefan-Boltzmann law:
\begin{align}
	p_{\rm cl} = \varepsilon_{\rm cl} = \gamma T^2_{\textrm{\tiny TE}}\,, \qquad\ {\rm [classical]}\,,
\label{eq_conf_eos}
\end{align}
where
\begin{align}
    T_{\textrm{\tiny TE}}(x) = T_0 e^{ - \phi(x)}\,,
\label{eq_TTE}
\end{align}
is the TE temperature~\eqref{eq_TE}. In Eq.~\eqref{eq_conf_eos}, the Stefan-Boltzmann coefficient 
\begin{align}
    \gamma = \frac{\pi k_B^2}{6\hbar v_F}\,,
    \label{eq_Eplus}
\end{align}
corresponds to one species of a Dirac fermion that has an equal number of right- and left-movers with the central charges $c_R = c_L = 1$. 

The scale anomaly~\eqref{eq_trace_anomaly} violates the classical equation of state~\eqref{eq_conf_eos}:
\begin{subequations}
\label{eq_AnomalousEverything}
\begin{align}
    \varepsilon \equiv \left\langle \mathcal{T}^0_{\ 0} \right\rangle & = \gamma T^2 (x) + \varepsilon_q^{(1)} \,,
\label{eq_E_anomalous} \\
    p \equiv  -\left\langle \mathcal{T}^x_{\ x} \right\rangle  & = \gamma T^2 (x) - \varepsilon_q^{(1)} \,.
\label{eq_P_anomalous}
\end{align}
\label{eq_EP_anomalous}
\end{subequations}
\!\!\!The anomalous split of the energy density and pressure is controlled by a characteristic energy-density scale~\cite{Bermond2024}:
\begin{align}
    \varepsilon_q^{(1)} = \frac{\hbar v_F }{24\pi}  \left[ \partial_x^2 \phi + (\partial_x \phi )^2  \right] \,.
\label{eq_epsilon1}
\end{align}

In the thermodynamic relations~\eqref{eq_EP_anomalous}, the quantity $T(x)$ plays the {\it formal} role of a quantum-corrected local temperature. This quantity differs from the classical TE temperature~\eqref{eq_TE}, 
\begin{align}
    \gamma T^2(x) = 
    \gamma T_{\textrm{\tiny TE}}^2(x) + \varepsilon^{(2)}_q(x)\,.
\label{eq_T_Luttinger}
\end{align}
due to a contribution of the conformal anomaly:
\begin{align}
    \varepsilon_q^{(2)} = \frac{\hbar v_F }{24\pi} \partial_x^2 \phi\,.
\label{eq_epsilon2}
\end{align}
Equations~\eqref{eq_T_Luttinger} and \eqref{eq_epsilon2} give us the quantum-corrected TE law~\eqref{eq_TE_quantum}. Notice that the new energy-density scales~\eqref{eq_epsilon1} and \eqref{eq_epsilon2} are local quantities that depend only on the background metric~\eqref{eq_LuttingerMetric} and its derivatives. 

In what follows, we employ numerical simulations of free fermions in a spin chain (lattice) in various static gravitational backgrounds to determine the anomalous contribution to the thermodynamics of the system. In particular, we will calculate the energy density~\eqref{eq_E_anomalous}, which in the continuum theory takes the following explicit form:
\begin{align}
	    \varepsilon = \frac{\pi k_B^2 T_0^2}{6 \hbar v_F} e^{-2\phi(x)} {+} \frac{\hbar v_F }{24\pi}  \bigl[ 2 \partial_x^2 \phi + (\partial_x \phi )^2  \bigr] \,.
\label{eq_E_explicit}
\end{align}
The first term on the right hand side corresponds to the classical Stefan-Boltzmann thermodynamics in a static background gravitational field, with the effect of gravity taken into account by the Tolman-Ehrenfest law, i.e. Eqs. \eqref{eq_TE_classical} and \eqref{eq_conf_eos}. The second term is of purely anomalous origin generated by vacuum fluctuations. This term is of particular relevance to the present work.

\vskip 1mm



\section{
Free thermal fermions
}
\label{sec_fermionic_thermal_covariances}

We now resort to a well-known discretization of free-fermionic Hamiltonians. Using staggered fermions and the Jordan-Wigner transformation~\cite{JordanWigner1928}, the Gibbs measure corresponding to the lattice realisation of Eq.~\eqref{eq_Gibbs_measure} is:
\begin{align}
    \mathcal{G} = \beta_0\sum_{i=1}^{N-1} \frac{e^{\phi(i)}}{4}\Big[\, X_i X_{i+1} \;+\; Y_i Y_{i+1} \Big]\,,
    \label{eq_Gibbs_discrete}
\end{align}
where $X$ and $Y$ are the Pauli matrices, and the integral in Eq.~\eqref{eq_Gibbs_measure} has been discretized over a one-dimensional lattice with the lattice spacing $a$. Here $N=2L$ is the number of sites, so that the open chain has $N-1=2L-1$ bonds, and $\phi(i)$ is the gravitational potential on the bond $(i,i+1)$. In Eq.~\eqref{eq_Gibbs_discrete} we introduce the inverse reference temperature in lattice units (which we will adopt from now on):
\begin{equation}
    \beta_0 = \frac{\hbar v_F}{k_B a} \cdot \frac{1}{T_0}\,.
    \label{eq_beta_0}
\end{equation}
Equation~\eqref{eq_Gibbs_discrete} is nothing but the Hamiltonian of the XX-model~\cite{Lieb1961, Barouch1971, Peschel2003}, which can be dealt with using Majorana fermions.

Let $\{c_i\}_{i=1}^{2N}$ be Majorana modes, $c_i^\dagger=c_i$, obeying $\{c_i,c_j\}=2\delta_{ij}$. These are linear combinations of the creation/annihilation operators, $a_k^\dagger$, $a_k$, of the fermionic field $\psi$.
Particularly, in terms of the latter, the Majorana modes are given by $c_{2i-1}=a^\dagger_i+a_i$, $c_{2i}=i(a^\dagger_i-a_i)$. Under the Jordan-Wigner transformation~\cite{JordanWigner1928}, one can associate Majorana operators to Pauli ones as $c_{2i-1}=Z_1\cdots Z_{i-1}X_i$, and $c_{2i}=Z_1\cdots Z_{i-1}Y_i$. Inverting these relations, one has for the Hamiltonian~\eqref{eq_Gibbs_discrete}:
\begin{align}
    \mathcal{G}= \frac{i}{4}\; \beta_0\sum_{i=1}^{N-1} e^{\phi(i)}\Big[\, c_{2i-1} c_{2i+2} - c_{2i} c_{2i+1} \Big].
\end{align}
This expression makes it clear that it is possible to write the Gibbs measure as 
\begin{equation}
    \mathcal{G} \equiv \beta_0 H\;=\; \frac{i}{4}\beta_0\, c^\mathsf{T} K\, c,
\end{equation}
where $K$ is a $2N\times2N$ antisymmetric matrix, $K^T=-K$. This result is well known, and it holds for any quadratic (free) Hamiltonian, up to constants~\cite{Bravyi2005, OnumaKalu2019, Altland2021}. In the above equation, we also implicitly defined the Hamiltonian $H$, for future reference.

In our specific case, the matrix $K$ is specified as:
\begin{equation}
    K_{2i-1,2i+2}=-K_{2i,2i+1}=\frac{e^{\phi(i)}}{2}
\end{equation}
Instead of dealing with the exact diagonalization of the full operator $\mathcal{G}$, which is a $2^N\times 2^N$ matrix, we can work with the matrix $K$ and infer thermodynamic properties thereof: $K$ is only $2N\times2N$-dimensional, therefore the dimensionality of the matrix to be diagonalized shifts from exponential to polynomial in the system size $N$, allowing one to treat large systems. 

Since the matrix $K$ is real antisymmetric, there exists a matrix $O\in O(2N)$ and a set of non-negative numbers $\{\omega_n\}_{n=1}^N$ such that
\begin{align}
  K \;=\; O^\mathsf{T}\Big(\bigoplus_{n=1}^N \omega_n J\Big) O,
  \qquad
  J \;=\; \begin{pmatrix} 0 & 1 \\ -1 & 0 \end{pmatrix}\,,
  \label{eq_K-canonical}
\end{align}
where $J$ is the $2\times 2$ symplectic unit matrix. In this basis, the Hamiltonian becomes a sum of independent two-mode blocks, 
\begin{align}
    H = \sum_n \frac{\omega_n}{2}\, i\, d_{2n-1}d_{2n}\,,	
\end{align}
with $d=Oc$ being the Majorana modes.

Denoting with angular brackets the expectation value over the Gibbs state, $\langle\,\mathcal{O}\rangle={\rm Tr}(\mathcal{O}e^{-\beta_0H})/Z$, the single block has fermionic occupation $n_F(\omega_n) = {(e^{\beta \omega_n}+1)}^{-1}$, implying (here and in the rest of this section $\beta\equiv\beta_0$, since the inhomogeneity is entirely encoded in $K$)
\begin{align}\label{eq:dd exp value}
  \langle i\,d_{2n-1}d_{2n}\rangle_\beta = 2n_F(\omega_n)-1 = -\tanh\!\Big(\frac{\beta \omega_n}{2}\Big).
\end{align}
In the basis of the $c_n$ modes, one defines the Majorana covariance matrix as:
\begin{align}
  \Gamma_{ij}
  \;\equiv\; \frac{i}{2}\,\Tr \big(\rho_\beta [c_i,c_j]\big),
  \label{eq_Gamma-def}
\end{align}
where $\rho_\beta=e^{-\beta_0 H}/Z$ is the Gibbs state. The covariance matrix can be inferred from Eq.~\eqref{eq:dd exp value}:
\begin{align}
  \Gamma^{(n)} \;=\; -\tanh\!\Big(\frac{\beta \omega_n}{2}\Big)\, J .
\end{align}
Rotating back with $O$ gives the compact result~\cite{OnumaKalu2019, Altland2021}:
\begin{align}
  \Gamma \;=\; O^\mathsf{T}\!\left(\bigoplus_{n=1}^N \Gamma^{(n)}\right)\! O\;=\; i\tanh\!\Big(\frac{i\beta K}{2}\Big).
\label{eq_Gamma-spectral}
\end{align}

Finally, once $\Gamma$ has been computed from $K$ using~\eqref{eq_Gamma-spectral}, the nearest-neighbor correlators follow directly~\cite{Barouch1971}:
\begin{align}
  \langle X_i X_{i+1}\rangle_\beta \;= & \; -\,\Gamma_{\,2i,\,2(i+1)-1}, \\
  \langle Y_i Y_{i+1}\rangle_\beta \;= & \; \Gamma_{\,2i-1,\,2(i+1)}.
  \label{eq_XXYY-from-Gamma}
\end{align}
Therefore, the energy density per site $i$ becomes:
\begin{align}
  \varepsilon^{E.D.}(\beta)
  &= \frac{1}{4}\left(\langle X_i X_{i+1}\rangle_\beta
       + \langle Y_i Y_{i+1}\rangle_\beta\right) \nonumber\\
  &=\frac{1}{4}\left(\Gamma_{\,2i-1,\,2(i+1)}
       -\Gamma_{\,2i,\,2(i+1)-1}\right)\,,
  \label{eq_bond-energy}
\end{align}
where we have introduced the superscript $E.D.$ to highlight the fact that this expression of the energy density is obtained with Exact Diagonalization. The site dependence of this expression depends on the local profile of $\beta=\beta_0e^{\phi(i)}$.

\section{Anomalous thermal response}
\label{sec_anomaly_computed}

To calculate the energy density of our system, we employ the Majorana method outlined in the previous section. Our aim is to find signatures of the quantum anomaly by examining the deviations of the numerically computed energy density $\varepsilon$ from the classical Tolman-Ehrenfest result, evaluated with the lattice equation of state in the local density approximation (see Sec.~\ref{sec_chain_flat}). 

In this section, we make all quantities dimensionless by absorbing the ultraviolet term $1/a$ into the inverse temperature $\beta$ at the exponent, expressing the lattice size $L$ in units of the lattice spacing $a$, and computing expectation values of dimensionless energy densities (multiplied by $a^2$). Working in natural lattice units, we first calculate the total energy of the system in a flat background in Sec.~\ref{sec_chain_flat}. We discuss a relation between dimensionful and dimensionless quantities in Sec.~\ref{sec_lattice_theory}, and then proceed to the calculation of the anomalous contributions to the local energy density in Sec.~\ref{sec_anomaly_numerical}.

\subsection{Spin chain in a flat background}
\label{sec_chain_flat}
The anomalous contribution to the energy density in Eq.~\eqref{eq_E_explicit} has been derived for a continuous system in an inhomogeneous gravitational background, and must be adapted to our setup. To do so, we employ the exact solution of the XX model, see e.g. ~\cite{Lieb:1961fr,Ashcroft76,Giamarchi:2003ooa}, and the dispersion relation is given by $\epsilon_k = \cos(k)$. In the thermodynamic limit (large $L$), the mean energy of the spin chain at inverse temperature $\beta$ is given by:
\begin{equation}\label{eq:exact_endens_XX}
    \overline{\varepsilon}_{XX}(\beta)=\frac{1}{2\pi}\int_{-\pi}^\pi \frac{\cos(k)}{e^{\beta\cos(k)}+1} \mathrm{d}k\,,
\end{equation}
where we use the overline to stress that this expression also contains the vacuum contribution. The latter can be obtained by a Sommerfeld expansion:
\begin{align}
    \overline{\varepsilon}_{XX}(\beta)=-\frac{1}{\pi}+\frac{\pi}{6\beta^2}+\mathcal{O}(1/\beta^4)\,.
    \label{eq_E_high_beta}
\end{align}
Therefore, we see that for the lattice system, even when subtracting the vacuum energy, Eq.~\eqref{eq_conf_eos} holds only up to $\beta^{-4}$ corrections, which become relevant at small inverse temperature $\beta \propto 1/T$. This means that, strictly speaking, we expect Eq.~\eqref{eq_E_high_beta} to hold only at large $\beta$. In the low-temperature limit at high $\beta$, one gets:
\begin{align}
    \overline{\varepsilon}_{XX}(\beta)=-\frac{\beta}{8} + \frac{\beta^3}{128}+\mathcal{O}(\beta^5)\,,
    \label{eq_E_low_beta}	
\end{align}
where the deviations from the classical thermodynamics in the continuum limit, Eqs.~\eqref{eq_conf_eos} and \eqref{eq_Eplus}, become apparent.

Nonetheless, we will also explore the more general relation, where the thermal energy of the spin system~\eqref{eq:exact_endens_XX} is supplemented by the anomalous corrections~\eqref{eq_E_explicit}:
\begin{align}\label{eq.anomalous_TE_XX}
    \varepsilon_{XX}=\varepsilon_{XX}^{T.E.}+\frac{\hbar v_F }{24\pi}  \bigl[ 2 \partial_x^2 \phi + (\partial_x \phi )^2  \bigr],
\end{align}
in the whole available temperature range.
In the above equation, $\varepsilon_{XX}^{T.E.}$ implements the Tolman-Ehrenfest relation, Eq.~\eqref{eq_TE}, as a Local Density Approximation (LDA): Eq.~\eqref{eq_TE} is a statement about the space-time dependence of the temperature profile, so one just needs to promote $\beta$ to $\beta(i)$ and therefore $\overline{\varepsilon}^{T.E.}_{XX}(i)=\overline{\varepsilon}_{XX}(\beta(i))$, where $i$ denotes the lattice site. 
Notice that, in Eq.~\eqref{eq.anomalous_TE_XX}, we are not comparing the lattice energy to the continuum Stefan–Boltzmann law, but to exact thermodynamic-limit equation of state of the homogeneous lattice model, evaluated at the local Tolman–Ehrenfest temperature. By doing so, we avoid possible lattice artifacts from appearing in the comparison, because they are accounted for both in the theoretical and the numerical models.

Also remark that in Eq.~\eqref{eq.anomalous_TE_XX} we have removed the overlines from~$\varepsilon$:
\begin{align}
	\varepsilon \equiv \overline{\varepsilon}_{XX} + \frac{1}{\pi}\,,
    \label{eq_epsilon}
\end{align}
By this notation we mean that the vacuum energy density $\varepsilon_{\rm vac} = -\pi^{-1}$ has been subtracted from the local energy density $\overline{\varepsilon}_{XX}$. In what follows, we will also drop the $XX$ subscript for notational convenience.

\begin{figure}
    \centering
    \includegraphics[width=0.85\linewidth]{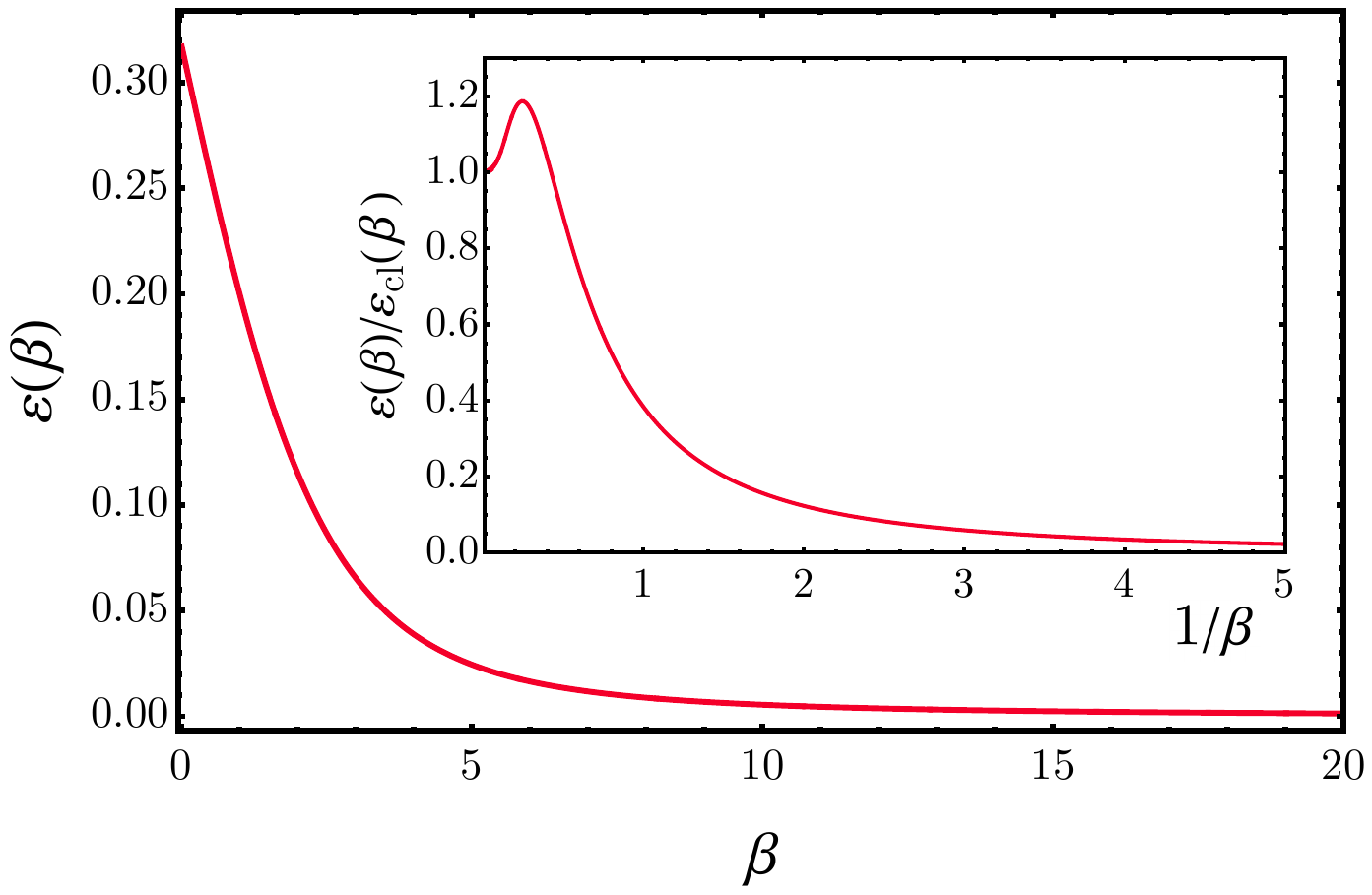}
    \caption{Thermal energy~\eqref{eq_epsilon} of the spin chain~\eqref{eq:exact_endens_XX} as a function of the inverse temperature $\beta$ in a flat background. The inset demonstrates the low-temperature limit~\eqref{eq_E_high_beta} normalized by the classical expression $\varepsilon_{\rm cl}  = \pi/(6 \beta^2)$.}
    \label{fig_epsilon}
\end{figure}

The thermal energy~\eqref{eq_epsilon} of the spin chain~\eqref{eq:exact_endens_XX} is shown in Fig.~\ref{fig_epsilon} as a function of the inverse temperature~$\beta$.

\subsection{Scale anomaly on the lattice: theory}
\label{sec_lattice_theory}

We are now ready to study the scale (conformal) anomaly as revealed by the deviation of the energy density from its classical Tolman-Ehrenfest profile. Since we are working with the discretized (lattice) formulation of the system, it is important to pay attention to the dimensionful physical scales and dimensionless quantities that enter the lattice formulation of the problem. In what follows, we briefly discuss these subtle issues.

Let us first consider the statistical Fermi distribution:
\begin{align}
	n_F = \frac{1}{e^{\varepsilon_p/(k_B T)} + 1}\,,
    \label{eq_n_F}
\end{align}
where $p$ is the absolute value of the wave vector of a particle $p = |\boldsymbol{p}|$ and $\varepsilon_p$ is its energy in the continuum limit. For the particle velocity $v_F$, one has the wave vector $p = 2\pi/\lambda$ with the wavelength $\lambda = v_F/\nu$ being a function of the frequency $\nu$. Then the energy of a massless fermion is:
\begin{align}
	\varepsilon_p = h \nu = \hbar v_F p \equiv \frac{\hbar v_F}{a} p_{\rm lat}\,,
\end{align}
where $p_{\rm lat} \equiv pa = 2\pi a/\lambda \equiv 2\pi/\lambda_{\rm lat}$ is the dimensionless wavevector expressed in terms of the dimensionless lattice wavelength $\lambda_{\rm lat}$, which is, in turn, determined in units of the lattice spacing $a$. 

The normalized dimensionless (lattice) energy dispersion of the lattice fermions is $\varepsilon^{\rm lat}_p = p_{\rm lat}$ such that the quantities in the exponential in the Fermi distribution~\eqref{eq_n_F} naturally collapse to the common factor:
\begin{align}
	\frac{1}{k_B T} \varepsilon_p = \beta p_{\rm lat}\,,
\end{align}
where, for the local Tolman-Ehrenfest temperature $T=T_{\textrm{\tiny TE}}(x)$ entering the LDA [see also Eq.~\eqref{eq_beta_0} for the definition of $\beta_0$]
\begin{align}
	\beta = \frac{\hbar v_F}{k_B a} \cdot \frac{1}{T_{\textrm{\tiny TE}}} \equiv \beta_0 e^{\phi}\,.
    \label{eq_beta}
\end{align}
This formula relates the dimensionless inverse temperature $\beta$ to the local physical temperature $T_{\textrm{\tiny TE}}$ and the lattice spacing $a$. One can see that the Fermi velocity $v_F$ plays the role of the speed of light $c$ in the standard unit conversion. Equation~\eqref{eq_beta} serves as a correct equivalent of the simplified expression $\beta = 1/T$. The latter is understood to be valid in the natural units $\hbar = v_F \equiv c = k_B = a = 1$.

With $\hbar$ and the Fermi velocity set to one, one represents Eq.~\eqref{eq.anomalous_TE_XX} with lattice derivatives:
\begin{align}
	    \varepsilon(x) = \varepsilon^{T.E.}(x) + \frac{1}{24\pi a^2} \Bigl(2 \Delta_x \phi(x) + \bigl(\nabla_x \phi(x)\bigr)^2 \Bigr) \,.
\label{eq_E_lattice_2}
\end{align}
On the right-hand side, we used the dimensionless lattice derivatives: the lattice gradient, $\nabla_x \phi = a \partial_x \phi$, and the lattice Laplacian, $\Delta_x \phi \equiv a^2 \partial^2_x \phi$. These operators, written here in a formal way, need to be discretized. 

The Laplacian can naturally be written as 
\begin{align}
	(\Delta_x \phi)(x) = \phi(x+a) + \phi(x-a) - 2 \phi(x)\,.
    \label{eq_Delta_lat}
\end{align}
In the continuum limit $a \to 0$, one gets 
\begin{align}
	(\Delta_x \phi)(x) \to a^2 \partial_x^2 \phi(x) + O(a^4)\,,
\end{align}
implying that Eq.~\eqref{eq_Delta_lat} is a natural and symmetric representation of a lattice Laplacian in one spatial dimension. 

On the contrary, the lattice derivative $\nabla_x \phi$ does not admit a symmetric form, as one can distinguish a forward derivative $\nabla^+_x \phi = \phi(x + a) - \phi(x)$ and a backward derivative, $\nabla^-_x \phi = \phi(x) - \phi(x- a )$. However, one can use a combination of those derivatives to represent the square of the gradient in Eq.~\eqref{eq_E_lattice_2}:
\begin{align}
	    (\nabla_x \phi)^2(x) = \frac{1}{2} \Bigl[ 
         & \Bigl(\phi(x+a) - \phi(x)\Bigr)^2 \nonumber \\
       + & \Bigl(\phi(x) - \phi(x-a)\Bigr)^2\Bigr]\,.
\end{align}
The above equation is a natural and symmetric lattice form of the last term in Eq.~\eqref{eq_E_lattice_2}, as in the continuum limit, one gets:
\begin{align}
	(\nabla_x \phi)^2(x) \to a^2 [\partial_x \phi(x)]^2 + O(a^4)\,.
\end{align}

Denoting the bond positions $x_i = a i$ with $i = 1,2, \dots$, the energies $\varepsilon_i = \varepsilon(x_i)$ and the potentials $\phi_i = \phi(x_i)$, one gets the lattice expression for the anomaly:
\begin{align}
	    \varepsilon_i -\varepsilon^{T.E.}_i=  &\, \frac{1}{24\pi a^2} \Bigl[2 \bigl(\phi_{i+1} + \phi_{i - 1} - 2 \phi_i\bigr) 
        \nonumber\\
        + &\, \frac{1}{2} \bigl(\phi_{i+1} - \phi_i\bigr)^2
        + \frac{1}{2} \bigl(\phi_i - \phi_{i-1}\bigr)^2 \Bigr]\,.
\label{eq_E_lattice_3}
\end{align}
In what follows, we will keep $a=1$ fixed.

\subsection{Anomalous energy density: numerical results}
\label{sec_anomaly_numerical}

We perform numerical simulations in a curved spacetime endowed with the static metric with the single nontrivial metric component $g_{00}$ parameterized by the scalar field $\phi = \phi(x)$, as described by Eqs.~\eqref{eq_metric1+1} and ~\eqref{eq_LuttingerMetric}. The code used for this work is available at~\cite{repo}. 

As we saw in the previous section, a spatially inhomogeneous metric can be handled as an inhomogeneity of the inverse temperature $\beta = \beta(x)$, given by Eq.~\eqref{eq_beta}, in the Gibbs measure~\eqref{eq_Gibbs_measure}:
\begin{align}
    \phi(x) =\log\bigl(\beta(x)/\beta_0\bigr)\,.
\end{align}
We simulate the system in the inhomogeneous temperature background encoded in the nonuniform variation of the inverse temperature. 
In particular, we will consider two representative cases. The first one is a smooth thermal step described by:
\begin{align}
	\beta(x)=\beta_0 - \Delta \tanh((x-L)/\delta)\,.
    \label{eq_delta_tanh}
\end{align}
where the parameter $\Delta < \beta_0$ describes the amplitude of the (inverse) temperature variation.

The second is a localized thermal spot at the center of the lattice:
\begin{align}
    \beta(x)=
    \beta_0 \exp\{ -\phi_\Delta \tanh^2[(x-L)/\delta]\}\,.
    \label{eq_beta_coldspot}
\end{align}
We take $\phi_\Delta > 0$ corresponding to a cold spot in the center of the system, whereas $\phi_\Delta < 0$ is a hot spot. In both profiles the parameter $L$ is the midpoint of the lattice and $\delta$ defines the spatial thickness of the variation; test performed at $\delta\approx a=1$ are expected to have significant lattice effects. We will analyse different features of Eq.~\eqref{eq_E_lattice_3} for these two profiles. In all calculations we set $L=600$, i.e.\ $N=1200$ sites; the profiles are evaluated on the bond index $x=i=1,\dots,2L-1$, so that $x=L$ is the central bond.

\begin{figure}
    \centering
    \includegraphics[width=0.47\textwidth]{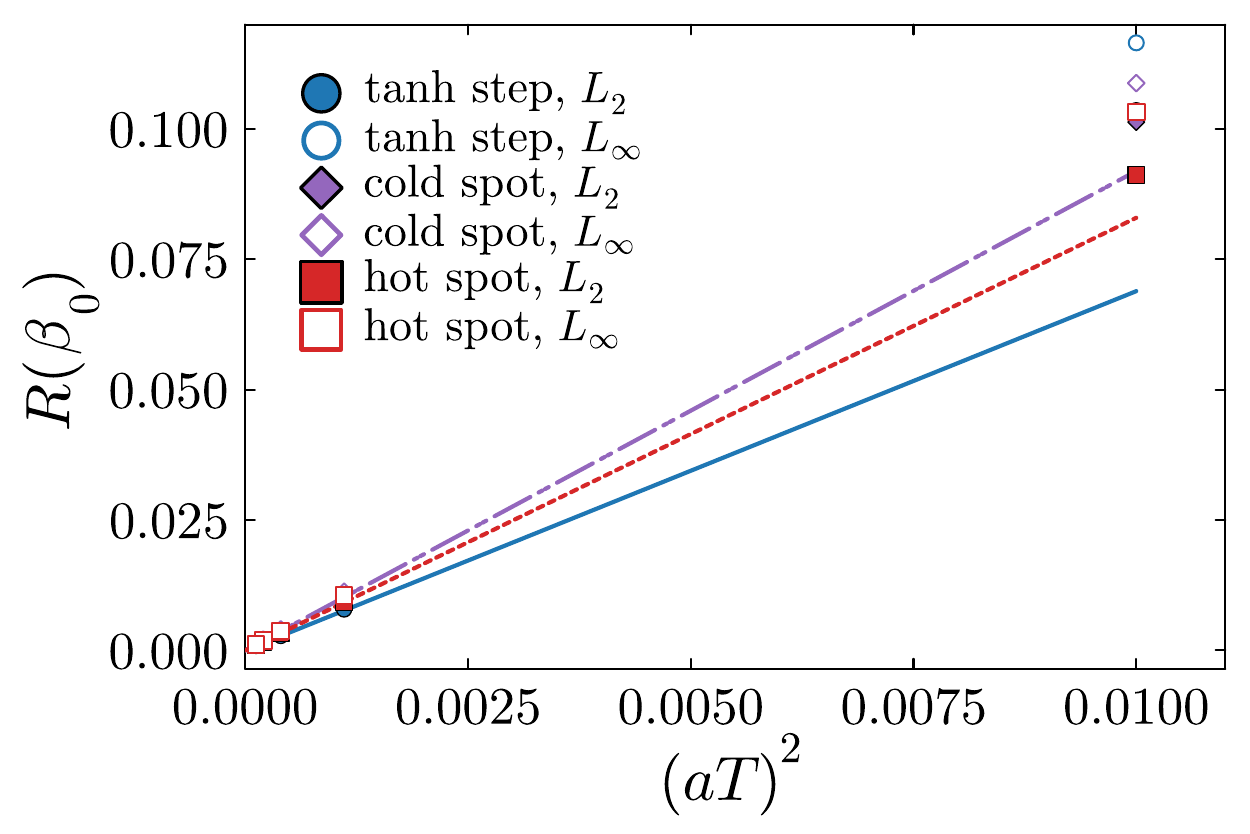}
    \caption{The residual $R$ of Eq.~\eqref{eq_residual} as a function of $(aT_0)^2=\beta_0^{-2}$, at fixed $\delta/\beta_0=0.5$, for the tanh step ($\Delta=4$), the cold spot ($\phi_\Delta=0.2$) and the hot spot ($\phi_\Delta=-0.2$). The lines shown in the figure are a simple fit through the origin (with $\beta_0^{-1}=10$ removed, to avoid its dominance over the fit) of a power-law scaling of $R$ calculated with the $L_2$ norm; all exponent are $\approx -2$, more precisely $-2.008$ for the smooth step and $-2.002$ for the cold and the hot spots. The color of lines indicates the corresponding temperature profile of the scattered points.}
    \label{fig:scaling}
\end{figure}

To begin with, we evaluate the relative residual: 

\begin{equation}
    R=\frac{\bigl\|\varepsilon^{E.D.} - \varepsilon\bigr\|}{\bigl\|\varepsilon^{E.D.} - \varepsilon^{T.E.}\bigr\|}\,.
    \label{eq_residual}
\end{equation}
Here, $\varepsilon^{E.D.}$ is given by Eq.~\eqref{eq_bond-energy}, $\varepsilon$ by Eq.~\eqref{eq_E_lattice_3}, $\varepsilon^{T.E.}$ is given by Eq.~\eqref{eq:exact_endens_XX} in the LDA approximation as explained in the previous section.
$||v||$ is the norm of a vector $v$ evaluated over the central bonds $|i-L|\leq L/4$: we use either the $L_2$ norm $||v||=\sqrt{\sum_i v_i^2}$ or the $L_\infty$ (max) norm $||v||=\max(|v_i|)$. The residual is computed as a function of $\beta_0$, keeping the ratio and $\delta/\beta_0=0.5$ fixed: at larger $\beta_0$ the constitutive relation between energy density and temperature approaches the continuum limit power law, and at the same time keeping the ratio $\delta/\beta_0$ fixed we ensure the two quantities approach the continuum limit at the same time (keep in mind both are in units of the lattice spacing $a$). Furthermore, for larger $\delta$ lattice effects due to the discretization of derivatives are suppressed. For this study we have set $\Delta=4$ and $\phi_\Delta=\pm0.2$, for the cold and hot spots, and spanned values of $\beta\in[10,90]$. Our results are shown in Fig.~\ref{fig:scaling}.
They demonstrate that the residue decreases as $1/\beta_0$ approaches zero, with an approximate linear behavior in $\beta_0^{-2}$.

\begin{figure}[!htb]
    \centering
    \includegraphics[width=0.47\textwidth]{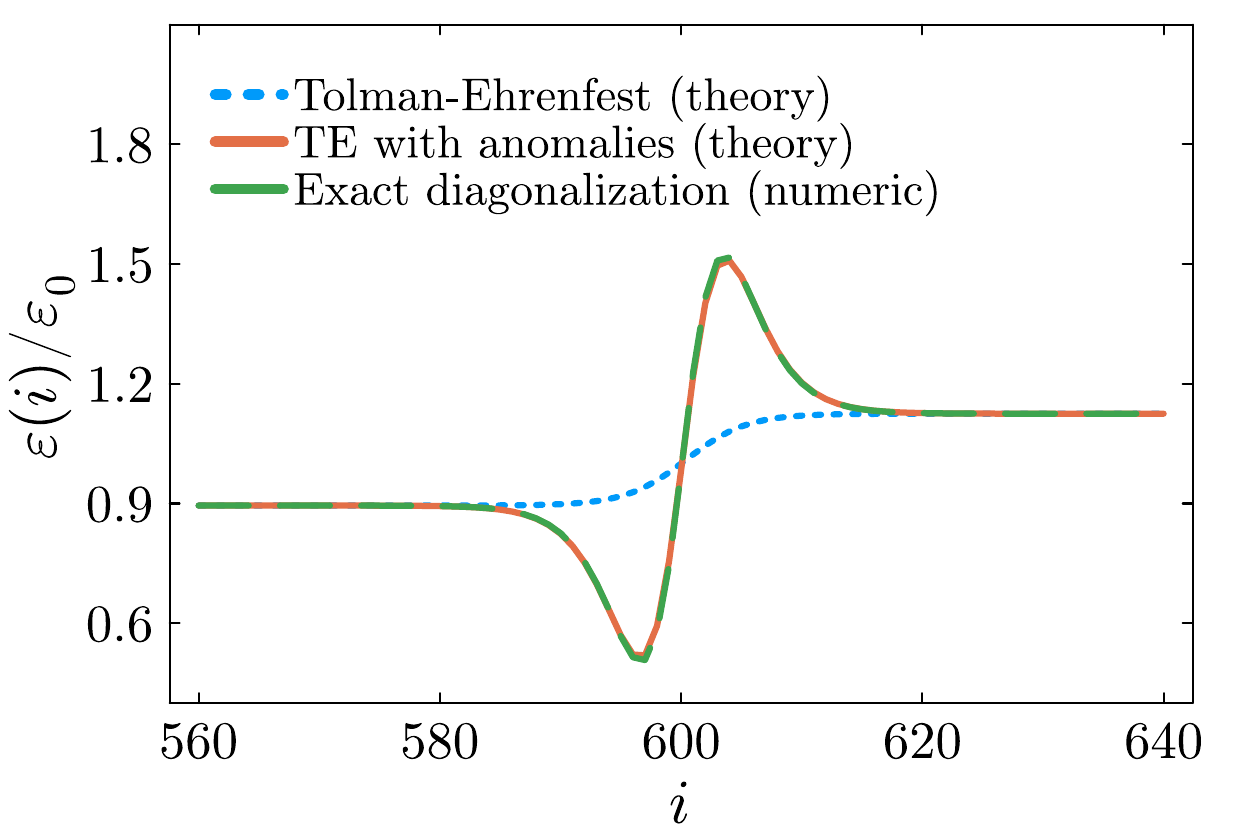}
    \caption{The energy density of free fermions for the smooth-step profile of the temperature variation~\eqref{eq_delta_tanh} with the background (inverse) temperature $\beta_0=70$, the temperature variation amplitude $\Delta = 4$ and the width $\delta=5$, shown as the function of the lattice spatial coordinate $i$. The blue dotted curve represents the classical thermal energy density of the XX model, whith the Tolman-Ehrenfest law applied in the LDA approximation. The dashed orange curve shows the lattice-discretized continuum thermal energy density~\eqref{eq.anomalous_TE_XX}, with quantum anomalies taken into account. The green line corresponds to the exact diagonalization result obtained numerically in the discretized system. All quantities are rescaled by $\varepsilon_0$, which is the the classical energy density in the center of the lattice: $\varepsilon_0=\varepsilon^{T.E.}(L)$.} 
    \label{fig_bump}
\end{figure}

Then we report the values of the energy density obtained by exact diagonalization and by the anomalous Tolman-Ehrenfest law \eqref{eq.anomalous_TE_XX}, compared to the classical expectations. Figure~\ref{fig_bump} studies the energy density in the inhomogeneous smooth-step background defined by Eq.~\eqref{eq_delta_tanh}. We refer to the figure's caption for the parameters used: we kept the temperature small to minimize lattice artifacts due to the non-quadratic dispersion relation.

The classical (LDA) thermal energy density follows the behavior of the TE temperature~\eqref{eq_TTE}, which rises monotonically with the lattice coordinate $i$. However, the total thermal energy contains, in addition, the anomalous contribution that gives a substantial correction due to thermal inhomogeneities~\eqref{eq_E_lattice_2}. The exact numerical diagonalization of the spin chain recovers the analytical result with excellent agreement. Figure~\ref{fig_bump} shows that the quantum anomaly leads to an unusual non-monotonic quantum response that qualitatively differs from the monotonic classical profile, thus confirming the analytical result of Ref.~\cite{Bermond2024}.

\begin{figure}
    \centering
    \includegraphics[width=0.47\textwidth]{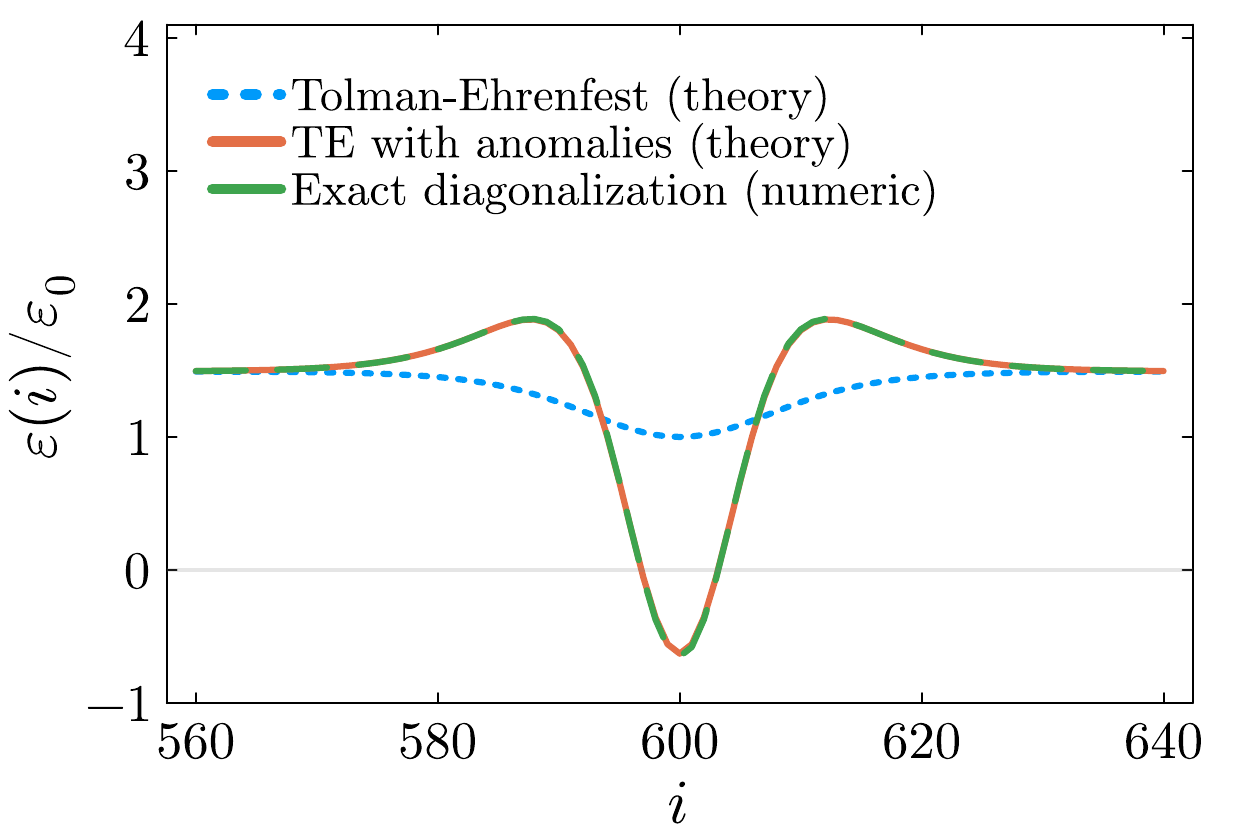}
    \caption{The same as in Fig.~\ref{fig_bump} but for the cold-spot profile~\eqref{eq_beta_coldspot} with the parameters $\beta_0=90$, $\phi_\Delta = 0.2$ and $\delta = 10$. This figure shows that if the system is put at a sufficiently low temperature, the energy density can become locally negative (i.e. smaller than the homogeneous flat-space vacuum energy).}
    \label{fig:negative_edens}
\end{figure}

Now we turn to the thermal spots profiles. In the previous example, we showed that the quantum anomaly can provide a sizable negative contribution to the energy density in an inhomogeneous thermal background. In the cold-spot configuration, these results are taken to the extreme when starting from a very low temperature, as shown in Fig.~\ref{fig:negative_edens}.

\begin{figure}
    \centering
    \includegraphics[width=0.47\textwidth]{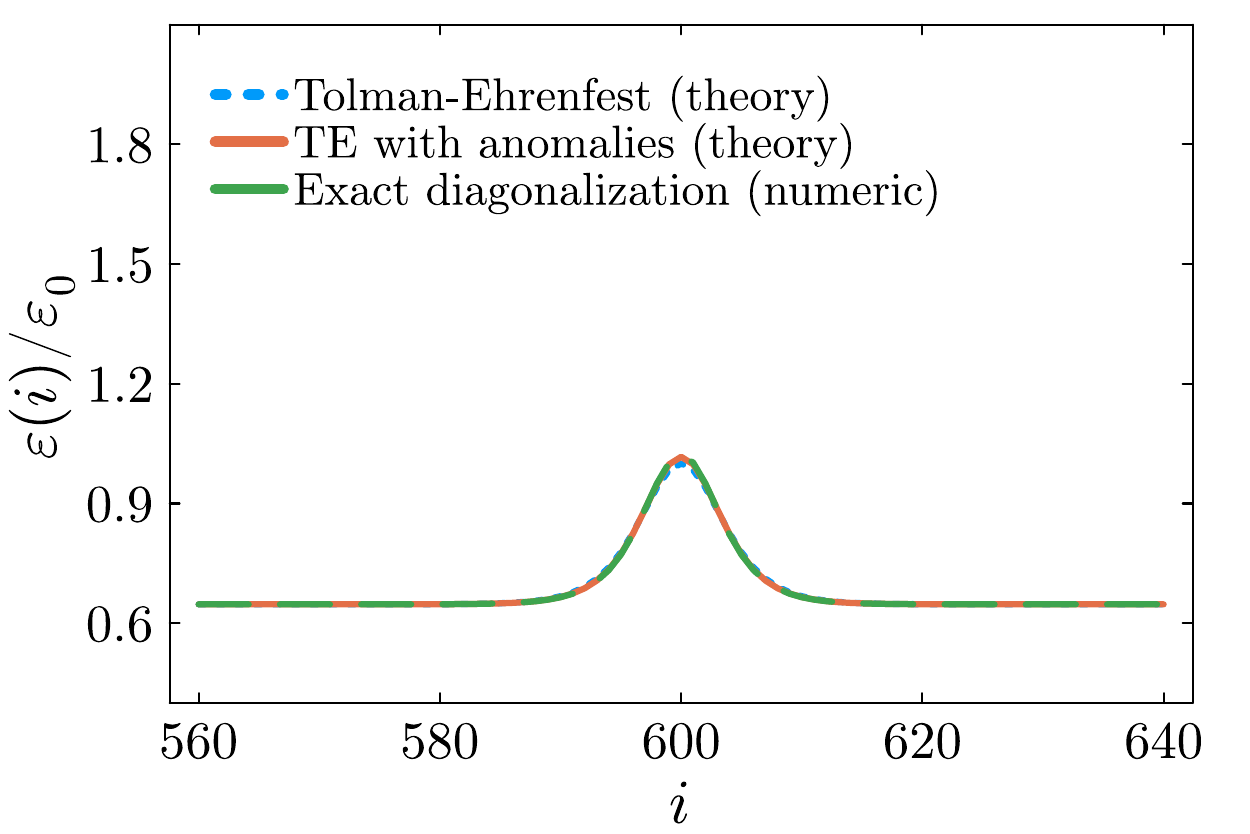}
    \caption{The same as in Fig.~\ref{fig:negative_edens} but in the hot-spot profile configuration, i.e. Eq.~\eqref{eq_beta_coldspot} with $\phi_\Delta = -0.2$. The other parameters are $\beta_0=5$,  and $\delta = 5$.}
    \label{fig:hotspot_edens}
\end{figure}

As expected, the classical thermal energy density develops a minimum in the cold region, in accordance with the Tolman–Ehrenfest relation and the conformal equation of state, Eqs.~\eqref{eq_TE} and \eqref{eq_conf_eos}. Since the background temperature is very small in this case, the quantum anomaly gives rise to a substantially more pronounced effect, as its contribution is sensitive not only to the amplitude of the temperature variation but also to the local curvature of the effective spacetime, encoded in the spatial derivatives entering Eq.~\eqref{eq.anomalous_TE_XX}. Consequently, even a modest temperature variation can generate a sizable anomalous contribution, provided that the background varies sufficiently rapidly in space. 

In the cold region, the negative contribution of anomalous quantum fluctuations overwhelms the positive classical thermal contribution, rendering the total local energy density negative (with respect to the homogeneous flat-space vacuum, which has been subtracted). This remarkable feature, which has no counterpart in the classical description of thermal equilibrium, is thus a direct manifestation of the quantum anomaly~\cite{Bermond2024}. The analytical prediction of ref.~\cite{Bermond2024} is once again supported by the numerical results for the lattice spin system displayed in Fig.~\ref{fig:negative_edens}, with minor deviations, which are very small deviations that take their larger values in the center of the cold spot.

Finally, we also investigate the hot-spot configuration in Fig.~\ref{fig:hotspot_edens}, this time for a larger value of the temperature, where we expect the agreement between the exact diagonalization and the analytic gradient corrections to be worse. In this case, however, due to the large temperature, the anomalous corrections are strongly suppressed. The result is that the exact calculation becomes indistinguishable from the  classical Tolman-Ehrenfest law.  

\section{Conclusions}

We have presented a numerical study of anomalous thermal equilibrium in a curved (1+1)-dimensional spacetime, using an exactly diagonalizable lattice spin-chain that maps onto free massless Dirac fermions. The main goal was to test, at the microscopic lattice level, the field-theoretical prediction that the classical Tolman-Ehrenfest relation is modified by quantum scale anomaly in a nontrivial gravitational background. We concentrated on the local energy density that can naturally be separated into a classical Tolman-Ehrenfest contribution and an additional anomalous term generated by quantum fluctuations in the inhomogeneous gravitational background~\cite{Bermond2024}. 

Our results show that---within the accuracy controlled by finite lattice size and associated discretization effects---the lattice data support the results derived from the field-theoretical analysis in the continuum limit. This agreement provides direct numerical evidence that the anomalous term is not merely an artifact of a specific continuum regularization scheme but rather a true physical manifestation of the scale anomaly in the thermodynamic properties of the system.

The anomaly is more pronounced in gravitational backgrounds that have large spatial gradients of the metric. In this regime, the anomalous term can become comparable to, or even dominate over, the classical thermal contribution. As a result, the total local energy density may become negative in certain spatial regions. This effect has no counterpart in the purely classical Tolman-Ehrenfest picture, where the equilibrium temperature profile alone determines the thermodynamic energy scale.

We have also analyzed the role of the lattice regularization. The spin-chain discretization reproduces the continuum behavior when the background varies smoothly on scales large compared with the lattice spacing. 
Our results show that the anomalous gravitational contribution essentially does not depend on the equation of state affected by the discretization effects. Deviations become slightly noticeable when the spatial variation of the background approaches the microscopic lattice scale. These deviations quantify the expected discretization effects and set a limit on the regime in which the spin-chain system accurately represents the continuum Dirac fermion theory in curved spacetime.

In summary, our numerical results provide strong support for the anomalous extension of the Tolman-Ehrenfest law. We have shown that exact diagonalization of microscopic lattice models allows us to probe anomalous thermodynamic effects induced by stationary curved backgrounds. Our study represents a step toward the investigation of analog gravitational phenomena in low-dimensional quantum spin-chain systems.

\begin{acknowledgments}
The work of MNC has been supported by the French National Agency for Research (ANR) within the project PROCURPHY ANR-23-CE300051-02. A.P. is funded by the European Union under grant agreement number 101198140 ``SPINNERET''. Views and opinions expressed are however those of the author(s) only and do not necessarily reflect those of the European Union or the granting authority. Neither the European Union nor the granting
authority can be held responsible for them. P.B. was supported by the Laboratory Directed Research and Development (LDRD) program of Los Alamos National Laboratory (LANL) under project number 20260043DR. We acknowledge the use of large language models (Chat GPT, Claude, Mistral Vibe) for cross-checks,
numerical code, and reviewing the text. We take full responsibility for the content of this paper.
\end{acknowledgments}

\bibliography{references}

\end{document}